\documentclass[%
 reprint,
superscriptaddress,
 amsmath,amssymb,
 aps,
]{revtex4-2}

\usepackage{graphicx}
\usepackage{dcolumn}
\usepackage{bm}

\begin{document}

\preprint{APS/123-QED}

\title{Spin correlation of the $p$-wave resonance in transmission measurements using polarized neutrons and a polarized La target}

\author{S.~Kawamura}
\email{kawamura@phi.phys.nagpya-u.ac.jp}
\affiliation{Nagoya University, Furocho, Chikusa, Nagoya 464-8602, Japan}
\author{S.~Abe}
\affiliation{Nagoya University, Furocho, Chikusa, Nagoya 464-8602, Japan}
\author{K.~Asai}
\affiliation{Nagoya University, Furocho, Chikusa, Nagoya 464-8602, Japan}
\author{S.~Endo}
\affiliation{Japan Atomic Energy Agency, 2-4 Shirakata, Tokai, Naka, Ibaraki 319-1195, Japan}
\author{V.~Gudkov}
\affiliation{University of South Carolina, Columbia, South Carolina 29208, USA}
\author{S.~Hayashi}
\affiliation{Nagoya University, Furocho, Chikusa, Nagoya 464-8602, Japan}
\author{L.~Hebenstiel}
\affiliation{Indiana University, Bloomington, Indiana 47401, USA}
\affiliation{Nagoya University, Furocho, Chikusa, Nagoya 464-8602, Japan}
\author{I.~Ide}
\affiliation{High Energy Accelerator Research Organization, 1-1 Oho, Tsukuba, Ibaraki 305-0801, Japan}
\author{M.~Iinuma}
\affiliation{Hiroshima University, Kagamiyama, Higashi-Hiroshima, 739-8527, Japan}
\author{K.~Inoue}
\affiliation{Japan Atomic Energy Agency, 2-4 Shirakata, Tokai, Naka, Ibaraki 319-1195, Japan}
\author{S.~Ishimoto}
\affiliation{High Energy Accelerator Research Organization, 1-1 Oho, Tsukuba, Ibaraki 305-0801, Japan}
\author{Y.~Iwashita}
\affiliation{Research Center for Nuclear Physics, The University of Osaka, Ibaraki, Osaka, 567-0047, Japan}
\author{T.~Iwata}
\affiliation{Hiroshima University, Kagamiyama, Higashi-Hiroshima, 739-8527, Japan}
\author{W.~Kambara}
\affiliation{Japan Atomic Energy Agency, 2-4 Shirakata, Tokai, Naka, Ibaraki 319-1195, Japan}
\author{Y.~Kawamura}
\affiliation{Comprehensive Research Organization for Science and Society, Tokai, Ibaraki 319-1106, Japan}
\author{S.~Kawasaki}
\affiliation{High Energy Accelerator Research Organization, 1-1 Oho, Tsukuba, Ibaraki 305-0801, Japan}
\author{A.~Kimura}
\affiliation{Japan Atomic Energy Agency, 2-4 Shirakata, Tokai, Naka, Ibaraki 319-1195, Japan}
\author{M.~Kitaguchi}
\affiliation{Nagoya University, Furocho, Chikusa, Nagoya 464-8602, Japan}
\author{R.~Kobayashi}
\affiliation{Japan Atomic Energy Agency, 2-4 Shirakata, Tokai, Naka, Ibaraki 319-1195, Japan}
\author{H.~Kohri}
\affiliation{Research Center for Nuclear Physics, The University of Osaka, Ibaraki, Osaka, 567-0047, Japan}
\affiliation{Nagoya University, Furocho, Chikusa, Nagoya 464-8602, Japan}
\author{S.~Kudo}
\affiliation{Nagoya University, Furocho, Chikusa, Nagoya 464-8602, Japan}
\author{T.~Matsushita}
\affiliation{Nagoya University, Furocho, Chikusa, Nagoya 464-8602, Japan}
\author{Y.~Miyachi}
\affiliation{Yamagata University, Koshirakawa, Yamagata 990-8560, Japan}
\author{T.~Morikawa}
\affiliation{Comprehensive Research Organization for Science and Society, Tokai, Ibaraki 319-1106, Japan}
\author{Y.~Murata}
\affiliation{Nagoya University, Furocho, Chikusa, Nagoya 464-8602, Japan}
\author{R.~Nakabe}
\affiliation{Japan Atomic Energy Agency, 2-4 Shirakata, Tokai, Naka, Ibaraki 319-1195, Japan}
\author{K.~Ohishi}
\affiliation{Comprehensive Research Organization for Science and Society, Tokai, Ibaraki 319-1106, Japan}
\author{T.~Oku}
\affiliation{Japan Atomic Energy Agency, 2-4 Shirakata, Tokai, Naka, Ibaraki 319-1195, Japan}
\author{T.~Okudaira}
\affiliation{Nagoya University, Furocho, Chikusa, Nagoya 464-8602, Japan}
\affiliation{Japan Atomic Energy Agency, 2-4 Shirakata, Tokai, Naka, Ibaraki 319-1195, Japan}
\author{M.~Okuizumi}
\affiliation{Nagoya University, Furocho, Chikusa, Nagoya 464-8602, Japan}
\author{H.~M.~Shimizu}
\affiliation{Nagoya University, Furocho, Chikusa, Nagoya 464-8602, Japan}
\author{K.~Shimodaira}
\affiliation{Nagoya University, Furocho, Chikusa, Nagoya 464-8602, Japan}
\author{W.~M.~Snow}
\affiliation{Indiana University, Bloomington, Indiana 47401, USA}
\author{Y.~Suto}
\affiliation{Ibaraki University, 2-1-1 Bunkyo, Mito, Ibaraki 310-8512, Japan}
\affiliation{Japan Atomic Energy Agency, 2-4 Shirakata, Tokai, Naka, Ibaraki 319-1195, Japan}
\author{S.~Takada}
\affiliation{Japan Atomic Energy Agency, 2-4 Shirakata, Tokai, Naka, Ibaraki 319-1195, Japan}
\author{R.~Takahashi}
\affiliation{Japan Atomic Energy Agency, 2-4 Shirakata, Tokai, Naka, Ibaraki 319-1195, Japan}
\author{Y.~Tsuchikawa}
\affiliation{Japan Atomic Energy Agency, 2-4 Shirakata, Tokai, Naka, Ibaraki 319-1195, Japan}
\author{N.~Wada}
\affiliation{Nagoya University, Furocho, Chikusa, Nagoya 464-8602, Japan}
\author{Z.~L.~Wang}
\affiliation{Nagoya University, Furocho, Chikusa, Nagoya 464-8602, Japan}
\author{T.~Yamaguchi}
\affiliation{Ibaraki University, 2-1-1 Bunkyo, Mito, Ibaraki 310-8512, Japan}
\affiliation{Japan Atomic Energy Agency, 2-4 Shirakata, Tokai, Naka, Ibaraki 319-1195, Japan}



\date{\today}

\begin{abstract}
We performed neutron transmission measurements at J-PARC, using a polarized epithermal neutron beam and a La metal target polarized by the static nuclear polarization method. We investigated the spin-dependent cross sections at the $p$-wave resonance at 0.75 eV in the $^{139}$La+n system, where a large parity-violating effect has been observed. The measured spin-dependent cross section at this resonance consists of three contributions: the helicity-dependent contribution associated with ${\bm \sigma}\cdot \hat{\bm k}_n$, the neutron–nucleus spin-spin contribution associated with $\bm{\sigma}\cdot \hat{\bm I}$, and the contribution associated with the correlation between the neutron spin and nuclear spin projected along the neutron momentum direction, $({\bm \sigma}\cdot \hat{\bm k}_n)(\hat{\boldsymbol{k}}_{n}\cdot\hat{\boldsymbol{I}})$. By taking into account the previously measured helicity-dependent and spin-spin contributions, we extracted the cross section associated with the $({\bm \sigma}\cdot \hat{\bm k}_n)(\hat{\boldsymbol{k}}_{n}\cdot\hat{\boldsymbol{I}})$ correlation at the $p$-wave resonance for the first time and obtained $1.68\pm 0.38$ b. Furthermore, the sum of the $\bm{\sigma}\cdot \hat{\bm I}$ correlation and the $({\bm \sigma}\cdot \hat{\bm k}_n)(\hat{\boldsymbol{k}}_{n}\cdot\hat{\boldsymbol{I}})$ correlation cross sections was consistent with the prediction of the $s$-$p$ mixing model using the neutron partial width of this $p$-wave resonance determined in a previous study. This work provides an important basis for evaluating systematic uncertainties in future search for the time-reversal invariance violation effects in this compound nuclear system.

\end{abstract}

\maketitle


\section{Introduction} \label{sec:intro}
Polarized neutron transmission through polarized nuclear targets provides a powerful method for investigating the spin dependence of the strong interaction between neutrons and nuclei. The neutron capture cross section depends on the relative orientation of the neutron and nuclear spins, and its spin dependence provides direct information on the properties of compound nuclear resonances, including the resonance spin and the neutron partial widths. Such measurements have been performed for several nuclides at $s$-wave resonances, where the spin-dependent cross section provides information on the spin of compound-nuclear states~\cite{POSTMA1964713, PhysRev.155.1330, PhysRevC.2.1137, PhysRevLett.31.1077, PhysRevC.8.2352, REDDINGIUS197484, Alfimenkov}. The neutron partial widths of $p$-wave resonances, which correspond to resonances with nonzero neutron orbital angular momentum $l=1$, also play a central role in studies of fundamental symmetry violation in compound nuclei. These widths are key parameters for quantifying the sensitivity to parity-violating effects arising from the weak interaction and to time-reversal invariance violating (TRIV) interactions~\cite{PhysRevC.97.065502,PhysRevC.97.034622,PhysRevC.104.014601,PhysRevC.101.064624,PhysRevC.111.034611,PhysRevC.105.054615,PhysRevC.106.064601,PhysRevC.107.054602}.

In medium-heavy nuclei, the parity-violating effects at $p$-wave resonances are enhanced compared to those observed in nucleon-nucleon interactions~\cite{MITCHELL2001157}. This enhancement is understood within the $s$-$p$ mixing model, in which opposite-parity compound resonances are mixed by the weak interaction~\cite{Sushkov:1982,BUNAKOV198393,FLAMBAUM1985352}. In particular, a parity-violating effect enhanced by a factor of approximately $10^6$ has been observed at the 0.75-eV $p$-wave resonance in the $^{139}$La + n system~\cite{ALFIMENKOV198393,Biryukov,MASUDA1989269,PhysRevC.39.1721,PhysRevC.44.2187,SHIMIZU1993293}. The parity nonconserving spin rotation of neutrons  has also been observed at this resonance~\cite{Heckel1984,Heil1999,Haseyama2002}. These results were consistent with the theoretical description based on the $s$-$p$ mixing model. A similar enhancement mechanism is expected to enhance the TRIV effects in compound nuclei~\cite{Bunakov:1982kc,Gudkov:1991qg}. The 0.75-eV $p$-wave resonance of the $^{139}$La + n system is therefore one of the candidate targets for the TRIV search~\cite{Bunakov:1982kc,Gudkov:1991qg,HAUTLE2000638,ISHIZAKI2021165845,10.1093/ptep/ptag156,PhysRevC.109.L041602,10.1093/ptep/ptag088}.

For the reaction between polarized neutrons and a polarized $^{139}$La target with nuclear spin $I=7/2$, the forward scattering amplitude, $f$, can be expressed as
\begin{equation}
\begin{aligned}
 f&=\alpha+\boldsymbol{\sigma}\cdot \boldsymbol{\beta}, \\
\boldsymbol{\beta}&=\beta_{\hat{\boldsymbol{I}}}\hat{\boldsymbol{I}}+\beta_{\hat{\boldsymbol{k}}_{n}}\hat{\boldsymbol{k}}_{n}+\beta_{\hat{\boldsymbol{k}}_{n}\times \hat{\boldsymbol{I}}}\hat{\boldsymbol{k}}_{n}\times \hat{\boldsymbol{I}}.
 \end{aligned}
  \label{eq:SA}
\end{equation}
Here, $\bm \sigma$ denotes the neutron spin operator, while $\hat{\bm I}$ and $\hat{\bm k}_n$ are unit vectors parallel to the nuclear spin and the neutron momentum, respectively. The quantities $\alpha$ and $\bm \beta$ denote the neutron-spin-independent and the neutron-spin-dependent parts of the forward scattering amplitudes, respectively, which can be expressed as follows:
\begin{equation}
    \begin{aligned}
&\alpha  =A^{\prime}+P_1 H^{\prime}(\hat{\bm{k}}_n \cdot \hat{\bm{I}})+P_2 E^{\prime}\left((\hat{\bm{k}}_n \cdot \hat{\bm{I}})^2-\frac{1}{3}\right), \\
&\beta_{\hat{\boldsymbol{I}}}  =P_1 B^{\prime}+P_2 F^{\prime}(\hat{\bm{k}}_n \cdot \hat{\bm{I}})+P_3 \frac{B_3^{\prime}}{3}\left((\hat{\bm{k}}_n \cdot \hat{\bm{I}})^2-1\right), \\
&\beta_{\hat{\boldsymbol{k}}_n}  =C^{\prime}+P_1 K^{\prime} (\hat{\bm{k}}_n \cdot \hat{\bm{I}})-\frac{1}{3} P_2 F^{\prime}+\frac{2}{3} P_3 B_3^{\prime}(\hat{\bm{k}}_n \cdot \hat{\bm{I}}),\\
&\beta_{\hat{\boldsymbol{k}}_n \times \hat{\boldsymbol{I}}}  =P_1 D^{\prime},
\end{aligned} \label{eq:SA_all}
\end{equation}
where $P_1$, $P_2$, and $P_3$ represent the target nuclear polarization of first-rank (vector), second-rank, and third-rank spherical tensors, respectively. The term proportional to $D'$, which describes the $\boldsymbol{\sigma}\cdot(\hat{\boldsymbol{k}}_{n}\times\hat{\boldsymbol{I}})$ correlation, is odd under both parity and time-reversal transformations and is therefore sensitive to TRIV effects~\cite{Kabir:1981tp,Stodolsky:1981vn,PhysRevC.90.065503,10.1093/ptep/ptag088}. However, other spin-dependent correlations can also contribute to the measured cross sections and become sources of systematic uncertainty in precision TRIV searches. Therefore, it is important to evaluate these contributions in the $^{139}$La system. For the $^{139}$La + n system, the effect associated with the neutron–nucleus spin-spin correlation, $\boldsymbol{\sigma}\cdot\hat{\boldsymbol{I}}$, has been measured through pseudomagnetic precession at thermal neutron energies~\cite{glattli:jpa-00209147}. More recently, the spin-dependent cross section associated with the $\boldsymbol{\sigma}\cdot\hat{\boldsymbol{I}}$ correlation was measured at the 0.75-eV $p$-wave resonance~\cite{PhysRevC.109.044606}. 

In this work, we report the first measurement of the spin-dependent cross section associated with the $({\bm \sigma}\cdot \hat{\bm k}_n)(\hat{\boldsymbol{k}}_{n}\cdot\hat{\boldsymbol{I}})$ correlation at this resonance, using a polarized epithermal neutron beam and a polarized La target. Since this correlation is proportional to the second power of neutron momentum, it requires the nonzero orbital angular momentum of the neutron and can therefore be studied using $p$-wave resonances.

\section{Experiment}
\subsection{Experimental setup at BL04 ANNRI}
\begin{figure*}[!htbp]
\includegraphics[width=2.0\columnwidth]{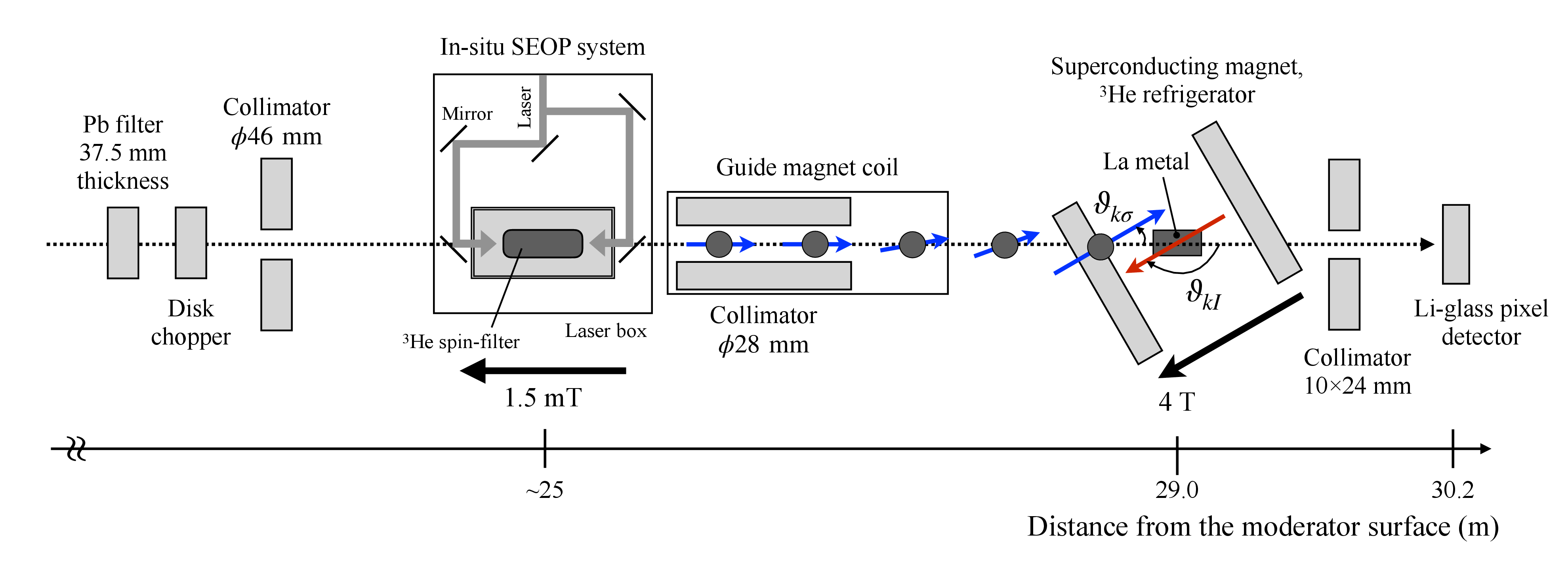}
\caption{\label{fig:setup} Top view of the experimental setup. The blue and red lines represent the neutron spin direction and the nuclear spin direction, respectively. The magnetic field applied to the target is parallel to the nuclear spin. Here, the angle $\vartheta_{k\sigma}$ between the neutron spin and the neutron momentum, and the angle $\vartheta_{kI}$ between the nuclear spin and the neutron momentum, are related by $\vartheta_{k\sigma} = 180^\circ - \vartheta_{kI}$.}
\end{figure*}

The transmission measurements were conducted with a pulsed neutron beam using the Accurate Neutron-Nucleus Reaction measurement Instrument (ANNRI) equipped at Beam Line 04 of the Material and Life Science Experimental Facility (MLF) at the Japan Proton Accelerator Research Complex (J-PARC)~\cite{IGASHIRA2009332,Kimura01072012,10.1021/acs.analchem.1c01233}. At the MLF, pulsed neutrons are produced via spallation reactions induced by the 3 GeV proton beam delivered from the Rapid Cycling Synchrotron (RCS). During the present measurement, the accelerator was operated in the double-bunch mode at a repetition rate of 25 Hz. The neutrons are moderated by a liquid-hydrogen moderator and transported to the beam line. Figure~\ref{fig:setup} shows a schematic top view of the experimental setup. A lead filter with a total thickness of 37.5 mm was inserted upstream of the experimental apparatus to attenuate fast neutrons and prompt $\gamma$-ray flashes. A disk chopper operated synchronously with the proton beam was employed to suppress background events caused by low-energy neutrons from preceding pulses (frame overlap). Two types of collimators were installed upstream of the target to define the neutron beam, resulting in a beam diameter of 25 mm at the target position. The downstream collimator was installed inside the guide coil and was fabricated from nonmagnetic stainless steel to minimize disturbances to the magnetic field. A neutron spin polarizer was installed approximately 25 m downstream of the moderator surface, while a superconducting magnet and a $^3$He refrigerator housing the target were placed at a flight path length of 29.0 m. A natural metallic lanthanum target was used with dimensions of $10\times 24$ mm$^2$ and a thickness of 19 mm. A guide coil was positioned between the neutron spin polarizer and the superconducting magnet to preserve the neutron polarization during transport. Measurements were conducted on two occasions: in January and June 2026. For the January measurements, no collimator was installed downstream of the target. For the June measurements, a LiF-polyethylene collimator with an aperture comparable to the target dimensions was placed downstream of the target. This was intended to suppress the background events resulting from the scattering of neutrons that did not pass through the target. 

As described later, measurements were conducted in January and June under a total of three different conditions. This was done to investigate how the magnitude of the observed asymmetry depends on the nuclear polarization $P_I$ and the angle $\vartheta$ between the neutron spin (or nuclear spin) and the direction of the neutron momentum. The experimental conditions and total measurement times are summarized in the Table~\ref{table:temp_sample}.


\subsection{Neutron polarization system}
A $^3$He neutron spin filter ($^3$He-NSF) was used to polarize epithermal and thermal neutrons~\cite{OKUDAIRA2020164301,TAKAHASHI2025170410}. The $^3$He-NSF consisted of a cylindrical glass cell with a diameter of 45 mm and a length of 200 mm, filled with approximately 3 atm of $^3$He gas. Because the neutron absorption cross section of $^3$He strongly depends on the relative spin orientation between the neutron and the $^3$He nucleus, polarized $^3$He selectively absorbs one neutron spin state while transmitting the other. For thermal neutrons, the absorption cross sections are approximately 0 and 10,666 barn for neutrons with spins parallel and antiparallel to the $^3$He nuclear spin, respectively. Consequently, a beam of polarized neutrons is produced by transmitting the incident beam through polarized $^3$He. The neutron polarization achieved with a $^3$He-NSF depends on the $^3$He polarization, the $^3$He number density, and the thickness of the cell. Since the absorption cross section decreases with increasing neutron energy, a larger $^3$He polarization and opacity are required to obtain a high neutron polarization in the epithermal energy region. In the present experiment, a 200-mm-long $^3$He-NSF optimized for neutrons with energies around 1 eV was employed. A neutron polarization exceeding 80\% was achieved for epithermal neutrons with energies below 1 eV~\cite{asai_SEOP_proc,asai_SEOP}. 

The $^3$He gas was polarized by the spin-exchange optical pumping (SEOP) method using a 110 W laser. An in-situ SEOP system was employed to maintain the $^3$He polarization continuously throughout the measurement. A magnetic field of approximately 1.5 mT, directed antiparallel to the neutron momentum, was generated by a holding coil surrounding the spin filter to preserve the $^3$He polarization. The $^3$He-NSF together with the optical components for SEOP was housed in a light-tight enclosure installed on the beam line. The neutron spin direction was reversed by flipping the $^3$He polarization using the adiabatic fast passage (AFP) nuclear magnetic resonance (NMR) technique. The $^3$He polarization was reversed every 10 minutes during the experiment. The polarized neutron beam produced by the $^3$He spin filter was transported to the superconducting magnet while maintaining its polarization with the guide coil.

\subsection{Nuclear polarization system}

\begin{figure}[!htbp]
 \includegraphics[width=0.9\columnwidth]{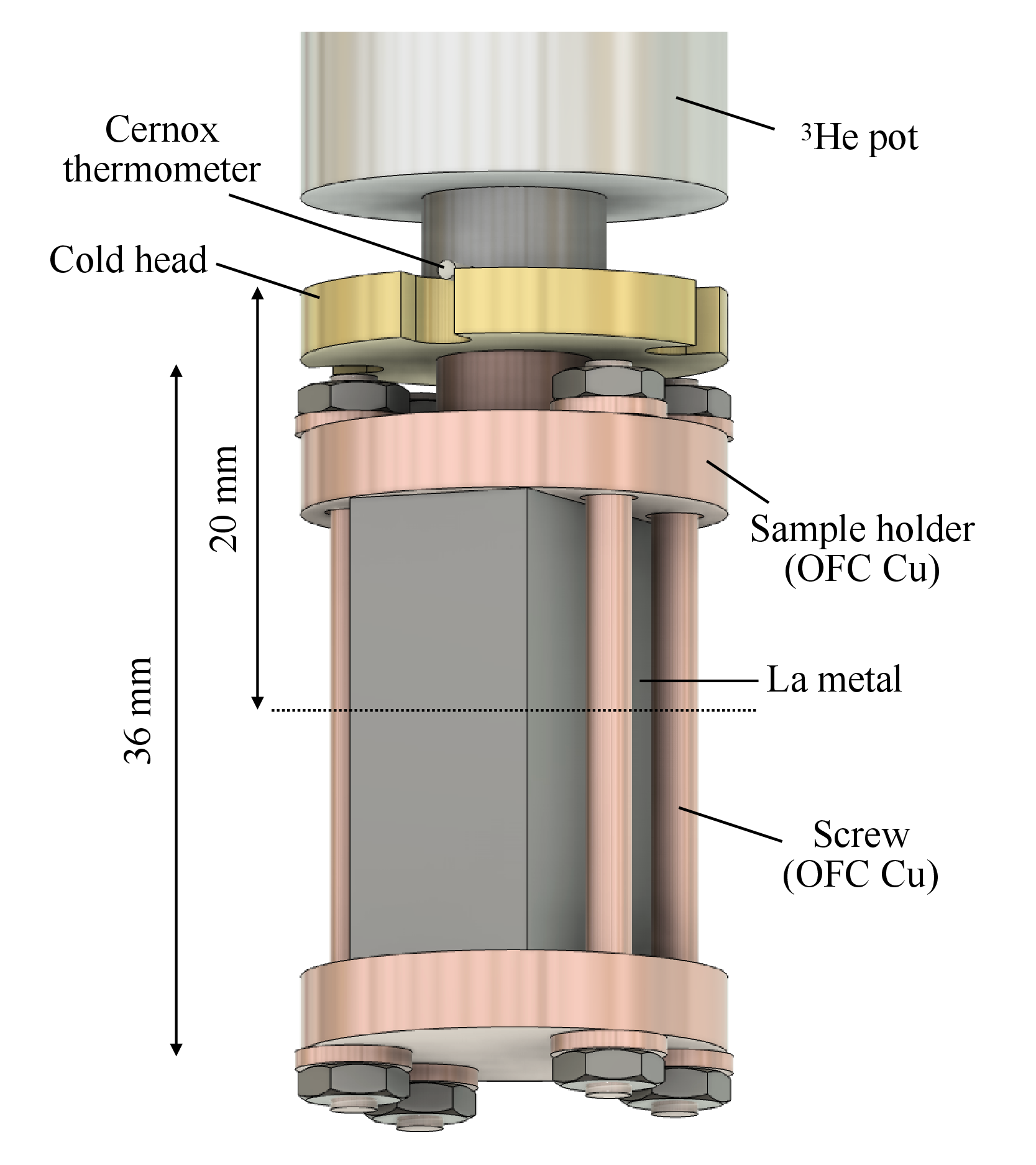}
    \caption{Configuration around the La target.}
    \label{fig:sample}
\end{figure}

The La target was polarized by the Brute-Force method under a high magnetic field and at low temperature. A magnetic field of 4 T, oriented at an angle $\vartheta_{kI}$ with respect to the neutron momentum $\hat{\bm k}_n$, was generated by a superconducting magnet consisting of a pair of Helmholtz coils located upstream and downstream of the target. A single-shot $^3$He refrigerator was installed inside the magnet to cool the target. The $^3$He pot, in which liquefied $^3$He accumulates, is the coldest part of the refrigerator. The lowest temperature achieved was approximately 0.31 K. In addition to measurements at the base temperature, measurements were also performed with the temperature of the $^3$He pot controlled at 5 K using a heater. As shown in Fig. \ref{fig:sample}, the La target was mounted on a cold head attached beneath the $^3$He pot through a sample holder. The sample holder consisted of two oxygen-free copper plates fastened with four screws, with the target clamped between them. The temperature sensor closest to the target was attached to the cold head, approximately 20 mm above the center of the target. A Cernox thermometer (CX-1030, Lake Shore Cryotronics) was used to monitor the temperature. The single-shot $^3$He refrigerator maintained the base temperature for approximately 18 h, after which the $^3$He gas was recondensed. Accordingly, the refrigerator was recondensed two or three times per day during the experiment. The nuclear polarization of the La target was estimated from the temperature measured by the Cernox thermometer using the Brillouin function, as described in Eq. \ref{eq:nuclear_pol}:
\begin{equation}
\begin{aligned}
    P_I&=\frac{2I+1}{2I}\coth\left(\frac{2I+1}{2I}\chi\right)-\frac{1}{2I}\coth\left(\frac{1}{2I}\chi\right) , \\
    \chi&\equiv \frac{\mu_{\rm La} B}{k_BT_{\rm sample}},
    \label{eq:nuclear_pol}
\end{aligned}
\end{equation}
where, $\mu_{\rm La}=+2.7830455(9)\mu_{N}$~\cite{KRUGER1977131} is the nuclear magnetic moment of $^{139}$La, $\mu_N$ is the nuclear magneton, $k_{B}$ is Boltzmann’s constant and $T_{\rm sample}$ is the sample temperature. In this measurement, an external magnetic field of $B=4~\rm T$ was applied to the target. The temperature was recorded every 15 seconds, and the average value during each measurement period was used to calculate the nuclear polarization.

The sample temperature, $T_{\rm sample}$, was assumed to be equal to the cold-head temperature, $T_{\rm CH}$, monitored by the Cernox thermometer described above. This assumption was based on the expectation of good thermal contact between the target and the cold head, as the target was clamped between the oxygen-free copper plates of the sample holder attached to the cold head. In addition, the effect of neutron-beam heating on the target temperature was evaluated. The energy dependence of the transmitted-neutron counts measured without the target was taken to represent the energy distribution of the incident neutron beam. This distribution was used as an input to a numerical calculation of the heat deposited in the target, yielding an estimated heat load of approximately 0.3~$\mu\mathrm{W}$. The corresponding temperature rise of the target was estimated to be less than 0.1~mK. The resulting relative change in the nuclear polarization was estimated to be approximately 0.03\%, which is negligible compared with the statistical uncertainty. Thus, the effect of beam-induced heating on the nuclear polarization can be neglected. The variation in the calculated nuclear polarization due to temporal fluctuations and measurement noise in the recorded temperature was estimated to be at most approximately 1.5\%. This uncertainty was taken into account in the asymmetry analysis. Table \ref{table:temp_sample} summarizes the experimental conditions and the corresponding nuclear polarization values for each measurement period.

\begin{table*}[htbp]
\centering
\caption{The experimental conditions and total measurement time.}
\label{table:temp_sample}
\begin{ruledtabular}
\begin{tabular}{c|ccc|ccc}
Measurement period & $\vartheta_{k\sigma}$ & $T_{\rm CH}$ (K) & $P_I$ & Proton beam power & Total proton shot & Total measurement time \\ 
\hline\hline
January 2026 & 30$^\circ$ & 0.314 & $5.56\times 10^{-3}$ & 712 kW & 4.2$\times 10^6$ & 46.8 h \\
January 2026 & 0$^\circ$ & 0.315 & $5.54\times 10^{-3}$ & 712 kW & 6.9$\times 10^6$ & 76.5 h \\
January 2026 & 0$^\circ$ & 5.17 & $3.38\times 10^{-4}$ & 712 kW & 2.4$\times 10^6$ & 26.4 h \\
June 2026 & 0$^\circ$ & 0.313 & $5.58\times 10^{-3}$ & 773 kW & 3.5$\times 10^6$ & 38.6 h \\
June 2026 & 0$^\circ$ & 5.02 & $3.48\times 10^{-4}$ & 773 kW & 3.3$\times 10^6$ & 36.1 h \\
\end{tabular}
\end{ruledtabular}
\end{table*}


\subsection{Neutron detector} \label{subsec:neutron_det}
\begin{figure}[!htbp]
 \includegraphics[width=1.0\columnwidth]{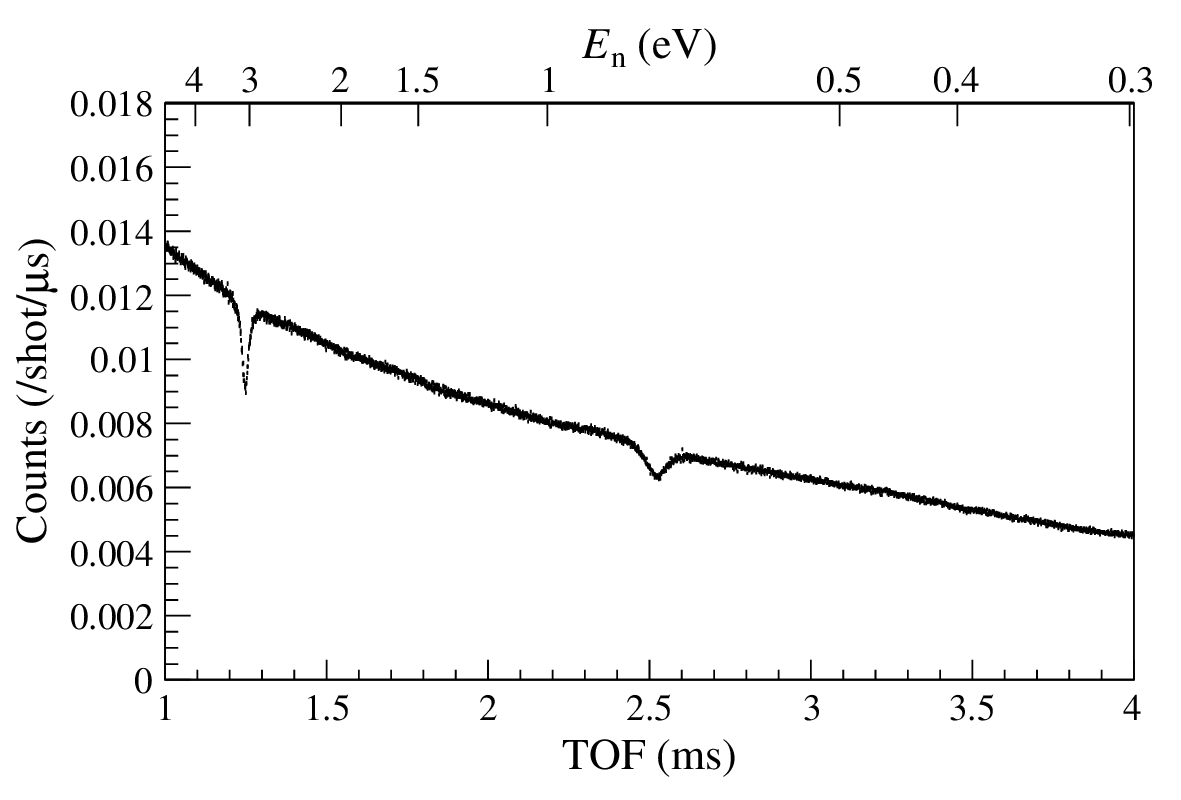}
    \caption{TOF spectrum of transmitted neutrons.}
    \label{fig:tof}
\end{figure}

Neutrons transmitted through the La target were detected on an event-by-event basis using a Model 2012 LiTA12 ($^6$Li Time Analyzer) neutron detector~\cite{SATOH2014363,doi:10.7566/JPSCP.8.051001}. The detector consisted of a $16 \times 16$ array of $^6$Li-glass scintillator pixels, each with an active area of $3 \times 3$ mm$^2$, giving a total of 256 pixels. Only the pixels corresponding to neutrons transmitted through the target and the downstream collimator aperture were used in the analysis. The detector was installed inside the beam duct at a flight-path length of 30.2 m from the moderator surface. The neutron energy, $E_{\rm n}$, was determined using the time-of-flight (TOF) method. Background events originating from $\gamma$ rays were significantly suppressed by selecting only neutron events in the pulse-height spectrum. The remaining $\gamma$-ray background was evaluated using measurements with Cd, In and Ag resonance filters containing isotopes with large neutron-capture resonances and was subtracted from the data. Before the subtraction, the residual $\gamma$-ray background at the TOF corresponding to the 0.75-eV resonance of $^{139}$La was on the order of $10^{-5}$ relative to the neutron counts, indicating that its contribution was negligible. The measured TOF spectrum is shown in Fig.~\ref{fig:tof}. The dips observed at TOF = 2.53 ms and 1.25 ms correspond to the 0.75-eV $p$-wave resonance of $^{139}$La and the 2.99-eV $s$-wave resonance of $^{138}$La, respectively.

\subsection{Measurement of the asymmetry}\label{subsec:meas_asym}
The spin-dependent asymmetry was measured by reversing the neutron spin direction relative to the neutron momentum.  The neutron polarization direction was defined as shown in Fig.~\ref{fig:setup}. The direction parallel to the neutron momentum direction, $\hat{\bm{k}}_n$, after transmission through the $^3$He spin filter was defined as up ($+$), while the antiparallel direction was defined as down ($-$). As previously mentioned, a 4 T magnetic field was applied to the target in a direction rotated by an angle $\vartheta_{kI}$ relative to the neutron momentum vector $\hat{\bm k}_n$. In this configuration, the nuclear spins are aligned parallel to the applied magnetic field. The neutron spins, which were longitudinally polarized by a $^3$He spin filter, were maintained by a guide coil that provided a longitudinal magnetic field. Near the superconducting magnet, the transverse component of the magnetic field along the beam path gradually increases due to the influence of the magnet's fringe field. The projection of the neutron spin onto the local magnetic field direction is an adiabatic invariant; furthermore, reversing the spin of the polarized helium also reverses the orientation of the polarized neutrons relative to the local magnetic field. Consequently, as the neutron spins follow the magnetic field along the beam path, they undergo an adiabatic rotation from the longitudinal direction toward the direction of the nuclear polarization. As a result, in the vicinity of the target, the neutron spins become either parallel or antiparallel to the direction of the nuclear polarization. 

Following the previously established definition of the neutron spin state, an up neutron spin corresponds to an orientation antiparallel to the nuclear spins, while a down neutron spin corresponds to an orientation parallel to them. In this case, the relationship between the neutron spin $\bm \sigma$, the nuclear spin $\hat{\bm I}$, and the neutron momentum $\hat{\bm k}_n$ can be expressed as follows:
\begin{equation}
\begin{aligned}
    &({\bm \sigma}\cdot \hat{\bm I})=-1,\quad ({\bm \sigma}\cdot \hat{\bm k}_n)=\cos\vartheta_{k\sigma}, \\
    &(\hat{\bm k}_n\cdot \hat{\bm I})=\cos\vartheta_{kI}=-\cos\vartheta_{k\sigma}. \label{eq:spin_relationship}
\end{aligned}
\end{equation}
Let $N_{+}$ and $N_{-}$ denote the transmitted neutron counts with neutron spins up and down, respectively. The transmission asymmetry is then defined as
\begin{equation}
 \varepsilon_S=\frac{N_--N_+}{N_-+N_+},
\label {eq:asym_eve}    
\end{equation}
where the transmitted neutron yields are expressed as
\begin{equation}
 N_\pm=\frac{1\pm p_{n}}{2}N_0\epsilon \exp\left[-\rho d (\sigma_0\pm S)\right],
\label {eq:trans_n}    
\end{equation}
where $p_{n}$ is the neutron polarization, $N_{0}$ is the incident neutron intensity, $\epsilon$ is the detection efficiency, $\rho$ is the number density of the target nuclei, $d$ is the target thickness, $\sigma_{0}$ is the spin-independent total cross section, and $S$ is the spin-dependent cross section including the nuclear polarization, $P_I$. Substituting Eq.~(\ref{eq:trans_n}) into Eq.~(\ref{eq:asym_eve}) yields
\begin{equation}
\varepsilon_S=p_{\rm {n}}\tanh(\rho d S).
\label {eq:asym}    
\end{equation}
The spin-dependent cross section $S$ consists of three contributions: the parity-violating term proportional to the neutron helicity, $\sigma_{{\bm \sigma}\cdot \hat{\bm k}_n}$, the spin-spin interaction between the neutron and the target nucleus, $\sigma_{\boldsymbol{\sigma}\cdot \hat{\boldsymbol{I}}}$, and the correlation among the neutron momentum, neutron spin, and nuclear spin, $\sigma_{({\bm \sigma}\cdot \hat{\bm k}_n )\cdot(\hat{\boldsymbol{k}}_n \cdot \hat{\boldsymbol{I}})}$. Considering the neutron and nuclear spin direction as shown in Eq.~\ref{eq:spin_relationship}, and using the angle $\vartheta_{k\sigma}$ between the neutron spin $\bm \sigma$ and the direction of the neutron momentum $\hat{\bm k}_n$, it is expressed as
\begin{equation}
 S=\sigma_{{\bm \sigma}\cdot \hat{\bm k}_n}\cos\vartheta_{k\sigma}-P_{I}\sigma_{\boldsymbol{\sigma}\cdot \hat{\boldsymbol{I}}}-P_{I}\sigma_{({\bm \sigma}\cdot \hat{\bm k}_n)(\hat{\boldsymbol{k}}_n \cdot \hat{\boldsymbol{I}})}\cos^2\vartheta_{k\sigma}.
 \label{eq:spin_dep_cross}
\end{equation}
Note that the numbers of incident neutrons were normalized
by the number of proton beam pulses before calculating the
asymmetry. The asymmetry was measured under three conditions: (a) $T_{\rm sample}=0.3~\rm K$, $\vartheta_{k\sigma}=30^\circ$, (b) $T_{\rm sample}=0.3~\rm K$, $\vartheta_{k\sigma}=0^\circ$ and (c) $T_{\rm sample}=5~\rm K$, $\vartheta_{k\sigma}=0^\circ$. 

\section{Analysis and results}

\subsection{Neutron polarization} \label{subsec:npol_ana}
\begin{figure}[h]
 \includegraphics[width=1.0\columnwidth]{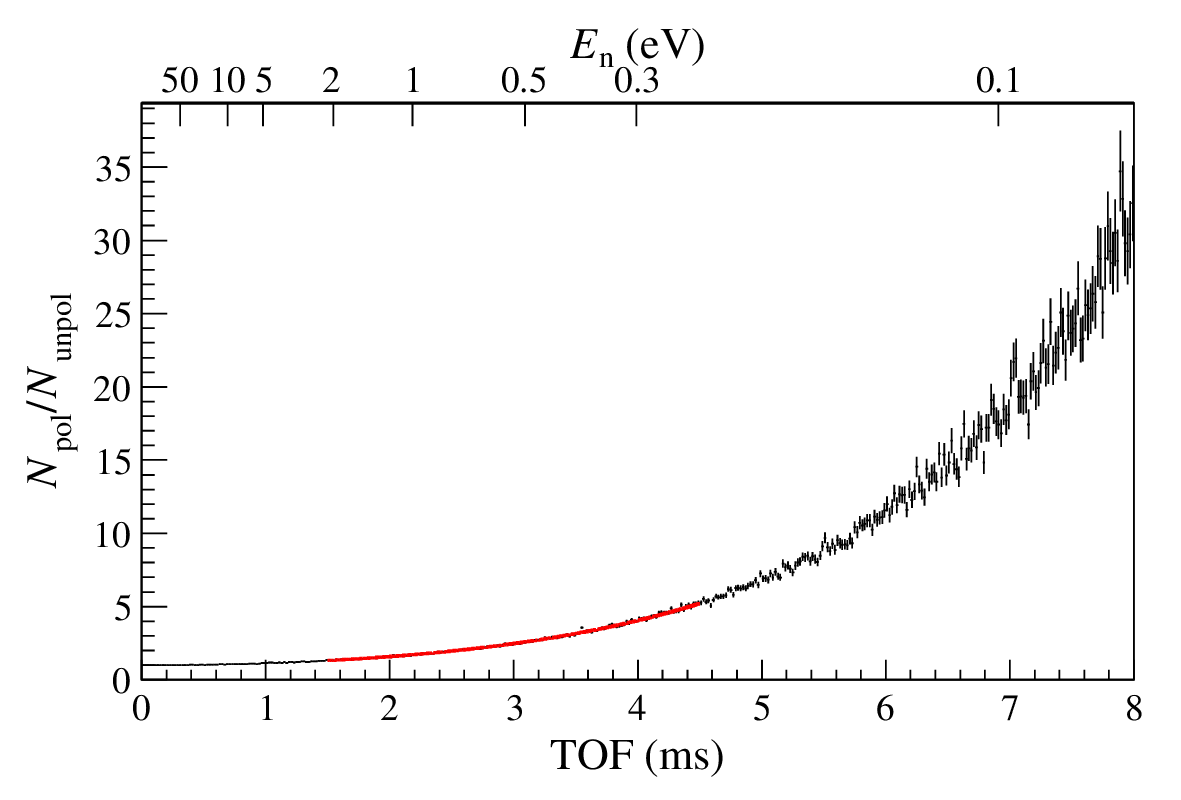}
    \caption{Ratio of the transmitted neutron counts for the polarized to the unpolarized $^3$He-NSF. The curved line shows the best fit.}
    \label{fig:div_npol}
\end{figure}

\begin{figure}[!htbp]
\centering
\begin{minipage}[b]{1.0\columnwidth}
    \centering
    \includegraphics[width=1.0\columnwidth]{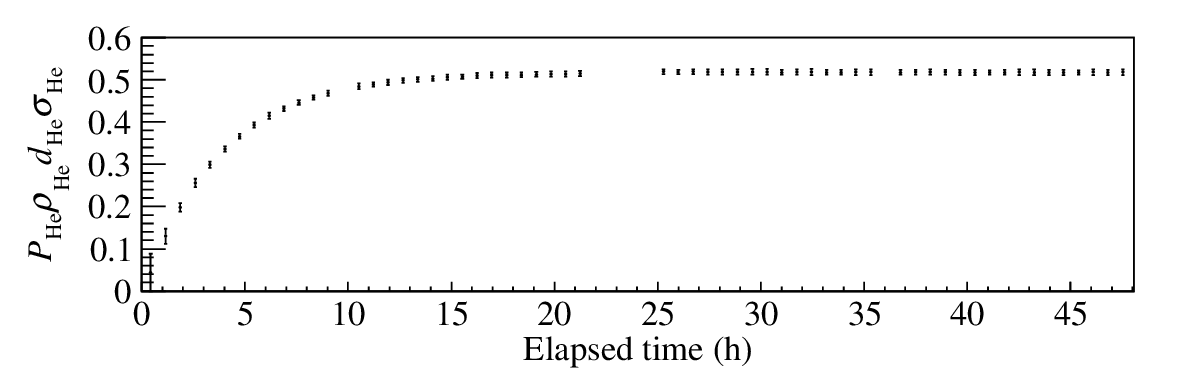}
    \vfill
    \centering
    \includegraphics[width=1.0\columnwidth]{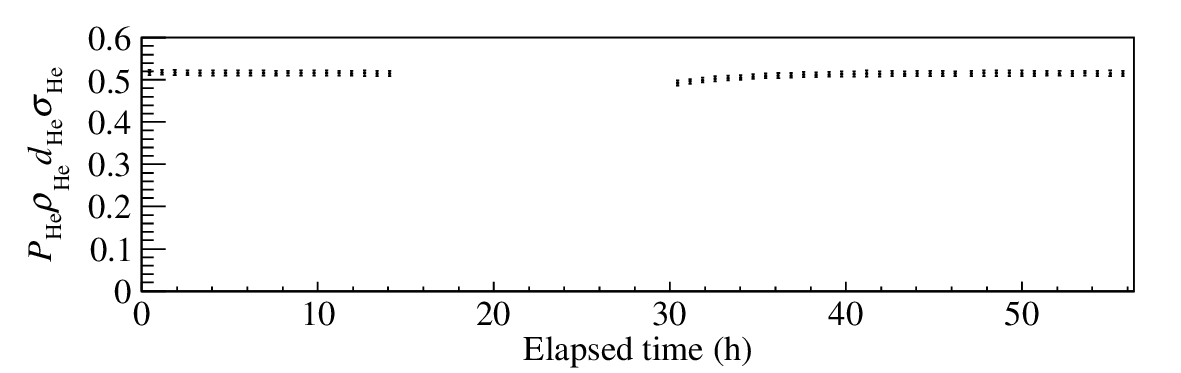}
\end{minipage}
\label{fig:pol_runs}
\caption{Time dependence of the $^3$He polarization ratio for $T_{\rm sample}=0.3~\rm K$ (top) and $T_{\rm sample}=5~\rm K$ (bottom) at $\vartheta_{k\sigma}=0^\circ$ in June experiments.}
\end{figure}

\begin{figure}[h]
 \includegraphics[width=1.0\columnwidth]{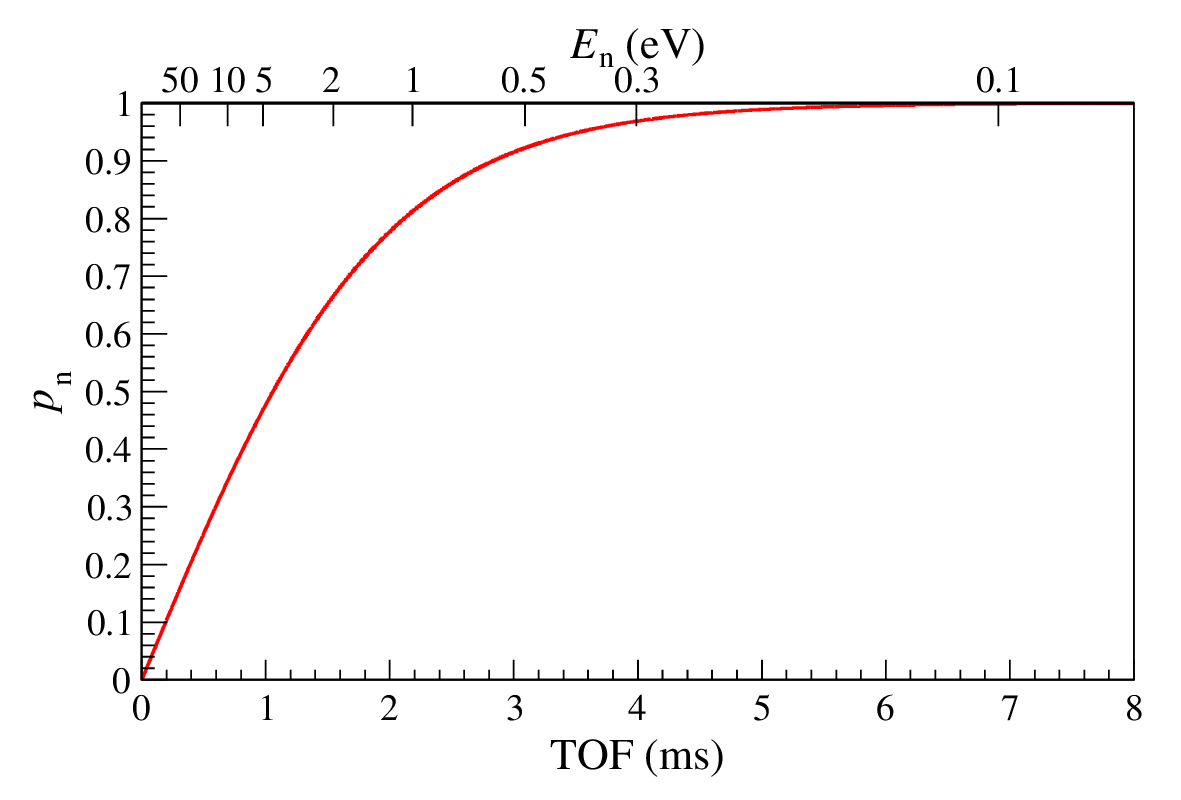}
    \caption{TOF dependence of neutron polarization.}
    \label{fig:npol_tof}
\end{figure}

The neutron polarization was evaluated from the polarization of the $^3$He spin filter. The $^3$He polarization was determined from the ratio of the transmitted neutron counts with polarized and unpolarized $^3$He. This ratio is expressed as
\begin{equation}
\frac{N_{\rm pol}}{N_{\rm unpol}}=\cosh\left(P_{\rm He}\rho_{\rm He}d_{\rm He}\sigma_{\rm He}\right),
\label {eq:pol_unpol}    
\end{equation}
where $P_{\rm He}$ is the $^3$He polarization, $\rho_{\rm He}$ is the $^3$He number density, $d_{\rm He}$ is the thickness of the $^3$He spin filter, and $\sigma_{\rm He}$ is the neutron-capture cross section of $^3$He. Here, $N_{\rm pol}$ represents the averaged transmitted neutron counts for both neutron spin states ($N_{+}+N_{-}$) to cancel the spin-dependent asymmetry derived from the polarization of the La target. The parameter $P_{\rm He}\rho_{\rm He}d_{\rm He}\sigma_{\rm He}$ was obtained by fitting the TOF dependence of the ratio $N_{\rm pol}/N_{\rm unpol}$ using Eq.~(\ref{eq:pol_unpol}) in the range between 1.5 and 11.5 ms, as shown in Fig.~\ref{fig:div_npol}. The time dependence of the obtained parameter is shown in Fig.~\ref{fig:pol_runs}. After the $^3$He polarization reached a saturated value, the difference in the neutron polarization between the two neutron spin states was less than 1\%.
The neutron polarization was calculated from the obtained parameter as
\begin{equation}
p_{n}=\tanh\left(P_{\rm He}\rho_{\rm He}d_{\rm He}\sigma_{\rm He}\right),
\label {eq:npol}    
\end{equation}
which corresponds to the analyzing power of the $^3$He spin filter. Figure~\ref{fig:npol_tof} shows the TOF dependence of the neutron polarization after the $^3$He polarization reached saturation. At TOF = 2.53 ms, corresponding to the 0.75-eV $p$-wave resonance of $^{139}$La, the maximum neutron polarization was 86.4 $\pm$ 0.5\%. The variation in the fitted parameter $P_{\rm He}\rho_{\rm He}d_{\rm He}\Delta\sigma_{\rm He}$ was 0.5\% when the fitting range was varied between 1.5 and 11.5~ms.

\subsection{Background correction of the asymmetry} \label{subsec:BG_cor}
The asymmetry with respect to the neutron spin direction was derived from the measured count rates. Since a background component that had not passed through the La sample was observed during the measurement, a background correction was applied. Let $N_+$ and $N_-$ denote the true event counts for neutron spins up and down, respectively. The background event counts for the spin-up and spin-down states are assumed to be equal as $N_{\rm BG}^{\rm La}$. The background event counts were estimated from the collimator-used measurements. The details of the measurement and estimation of the  background contributions are described in Appendix~\ref{sec:BGestimate}.

\begin{table*}
\centering
\caption{The resonance parameters of $^{139}$La$+n$ for low energy neutrons. The resonance parameters $E_{\rm r}, J, l, \Gamma^\gamma, g$ and $\Gamma^{\rm n}$ are resonance
energy, resonance spin, orbital angular momentum, gamma width, $g$ factor, and neutron width, respectively. The parameters are
taken from Ref.~\cite{Endo_La}.}
\label{table:respar} 
\begin{ruledtabular}
\begin{tabular}{ccccc}
   $E_{\rm r}~(\rm{eV})$ & $J$ & $l$ & $\Gamma^\gamma~(\rm {meV})$ & $g\Gamma^{\rm n}~(\rm {meV})$ \\ 
 \hline
  $-38.8\pm 0.4$ & 4 & 0 & $60.1\pm 0.5$ & $346\pm 10$ \\ 
  $0.750\pm 0.001$ & 4 & 1 & $41.5\pm 1.0$ & $(3.66\pm 0.05)\times 10^{-5}$ \\  
  $72.30\pm 0.01$ & 3 & 0 & $68.6\pm 4.6$ & $12.7\pm 0.8$ \\ 
\end{tabular}
\end{ruledtabular}
\end{table*}

The sum of the true event counts is given by $N_++N_-=2N_0T$. Here, $T$ is the transmission ratio of the target calculated using resonance parameter listed in Table~\ref{table:respar}. Under these assumptions, the magnitude of the asymmetry measured in the presence of background events, as defined in Eq.~(\ref{eq:asym_eve}), is expressed as
\begin{equation}
    \varepsilon'_S=\frac{N_--N_+}{N_-+N_++2N_{\rm BG}^{\rm La}}=\frac{\varepsilon_S}{1+R_{\rm BG}^{\rm La}},
\end{equation}
where $\varepsilon_S$ denotes the true asymmetry as shown in Eq.~\ref{eq:asym} and the background ratio was defined as $R_{\rm BG}^{\rm La}\equiv N_{\rm BG}^{\rm La}/(N_0T)$. Therefore, the true asymmetry can be obtained as
\begin{equation}
    \varepsilon_S=(1+R_{\rm BG}^{\rm La})\varepsilon'_S. \label{eq:asym_bg_cor}
\end{equation}

\begin{figure}
    \centering
    \includegraphics[width=1.0\linewidth]{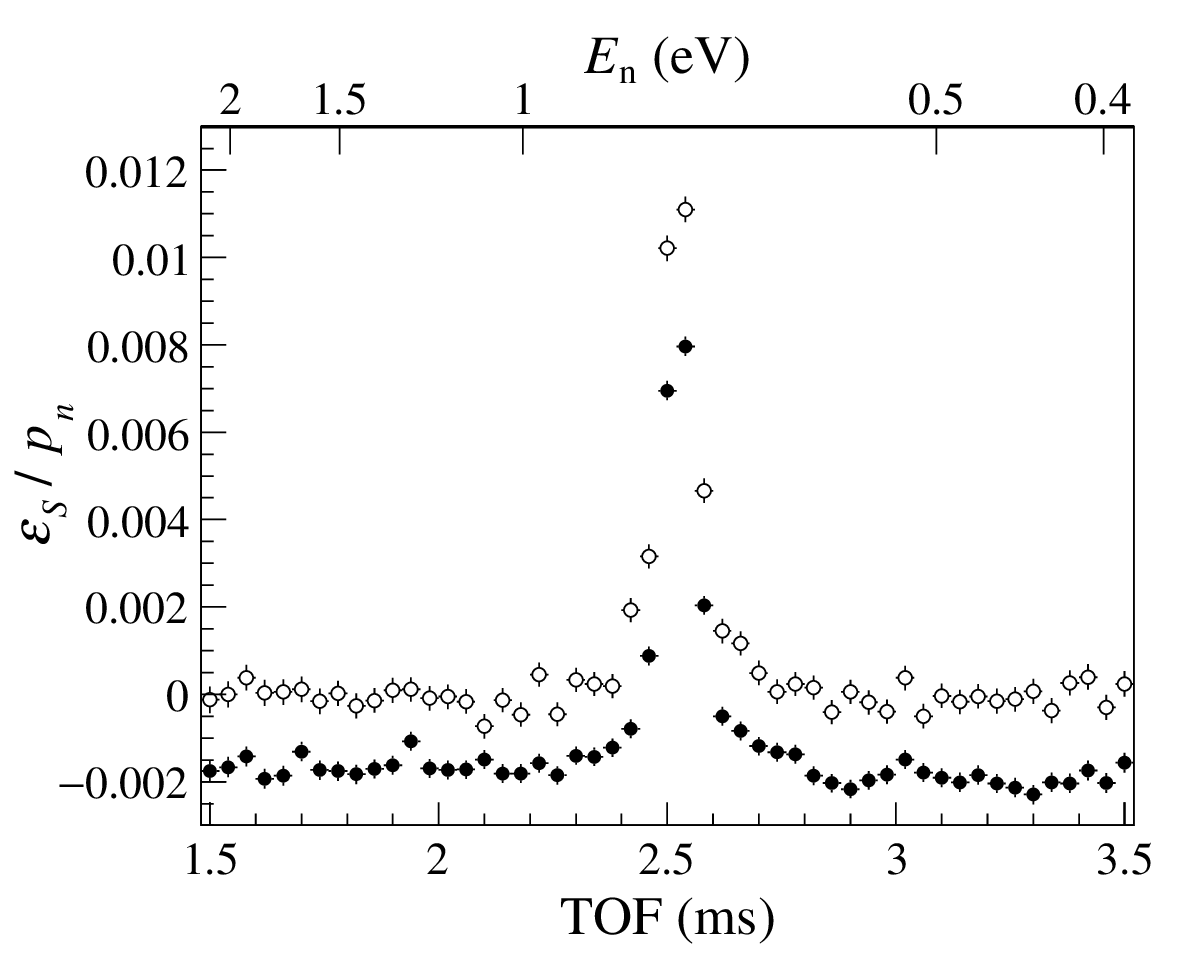}
    \caption{Comparison of the asymmetry for different nuclear polarization, $P_I$, at the same angle, $\vartheta_{k\sigma}=0^\circ$. Black and white points correspond to the condition (b) and (c), respectively.}
    \label{fig:asym_poldep}
\end{figure}

\begin{figure}
    \centering
    \includegraphics[width=1.0\linewidth]{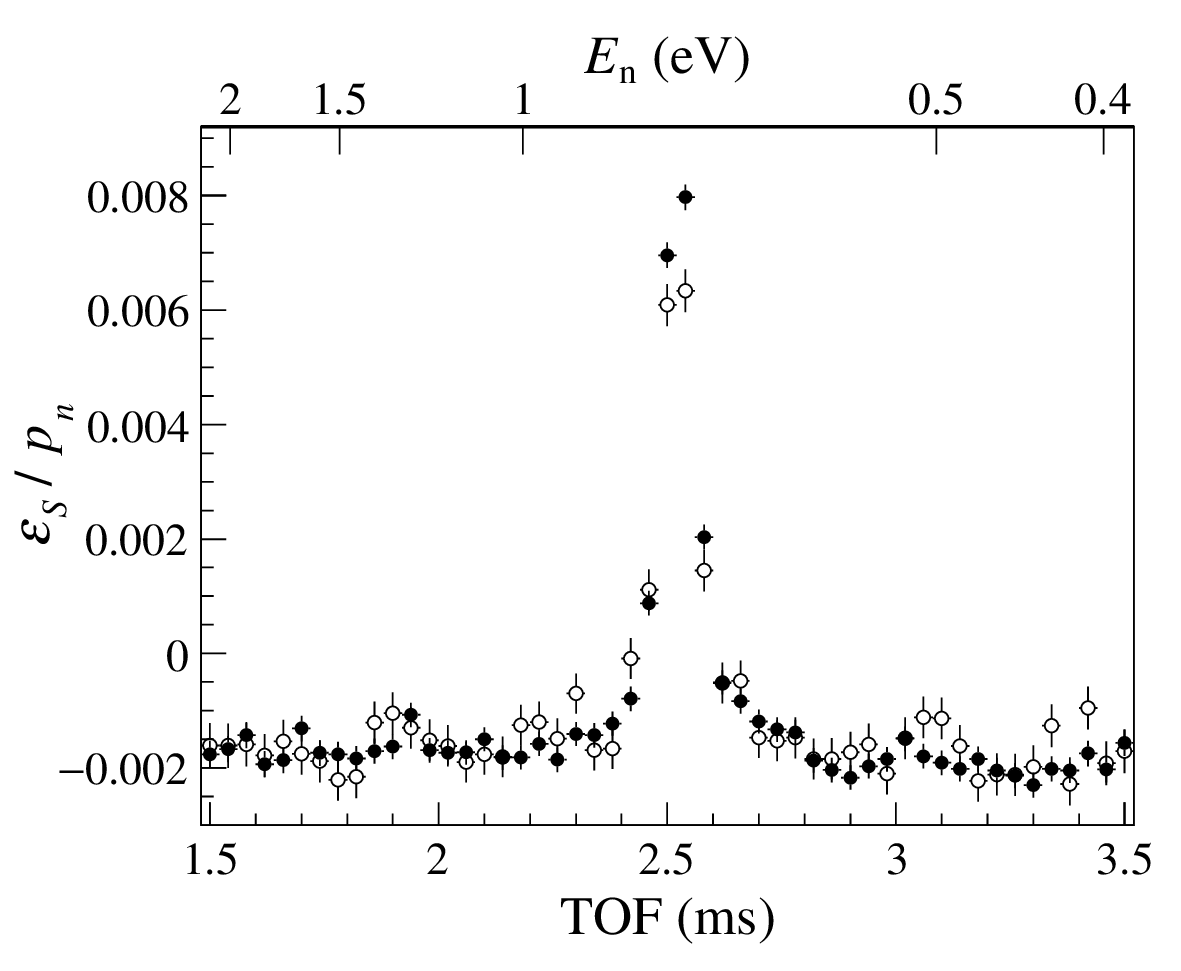}
    \caption{Comparison of the asymmetry for different angle, $\vartheta_{k\sigma}$, at the same nuclear polarization, $P_I=0.55\%$. Black and white points correspond to the condition (b) and (a), respectively.}
    \label{fig:asym_angledep}
\end{figure}

The background correction was applied individually to each detector pixel using the corresponding estimated value of $R_{\rm BG}^{\rm La}$. The resulting values of $R_{\rm BG}^{\rm La}$ were averaged over the detector pixels, yielding representative values of 0.16 for the January 2026 measurements, in which no collimator was used, and 0.06 for the June 2026 measurements, in which a (10~{mm}$\times$24~{mm}) collimator was used. The uncertainties in the correction factors, (1+$R_{\rm BG}^{\rm La}$), arising from counting statistics and the fitting procedure were estimated to be less than 1\%. These corrections were applied to the measured asymmetries using Eq. (\ref{eq:asym_bg_cor}). Figure~\ref{fig:asym_poldep} shows a comparison of the asymmetries obtained at different nuclear polarization, $P_I$, while Figure~\ref{fig:asym_angledep} shows a comparison of the asymmetries at different angles, $\vartheta_{k\sigma}$. These asymmetries are normalized by the neutron polarization $p_n$. A prominent peak is observed at TOF = 2.53 ms, corresponding to the 0.75-eV $p$-wave resonance of $^{139}$La. For the low-temperature measurement [condition (a) and (b)], the asymmetry exhibits an overall negative offset around the resonance. This phenomenon originates from the spin-dependent cross section associated with the negative $s$-wave resonance listed in Table~\ref{table:respar}, corresponding to the neutron-spin and nuclear-spin correlation term in Eq.~(\ref{eq:spin_dep_cross}). It can be seen that for two types of asymmetry with high nuclear polarization and different angles, a difference appears in the peak portion of the $p$-wave resonance as shown in Figure~\ref{fig:asym_angledep}.

\subsection{Spin-dependent cross sections at the $p$-wave resonance} \label{subsec:spin_dep_cs}
The spin-dependent cross section, $S$, was obtained from the asymmetry, $\varepsilon_S$. As shown in Eq.~(\ref{eq:asym}), the magnitude of the asymmetry depends on the areal density of the target, $\rho d$. The sum of the spin-dependent cross sections, including the nuclear polarization $P_I$, was obtained by applying the inverse hyperbolic tangent function, artanh, to $\varepsilon_S/p_n$ and then dividing the result by the areal density, $\rho d$. As described in Appendix~\ref{sec:rhod}, the areal density, $\rho d$ was obtained as $0.0478 \pm 0.0001~\rm{atoms/barn}$.

\begin{figure}
    \centering
    \includegraphics[width=1.0\linewidth]{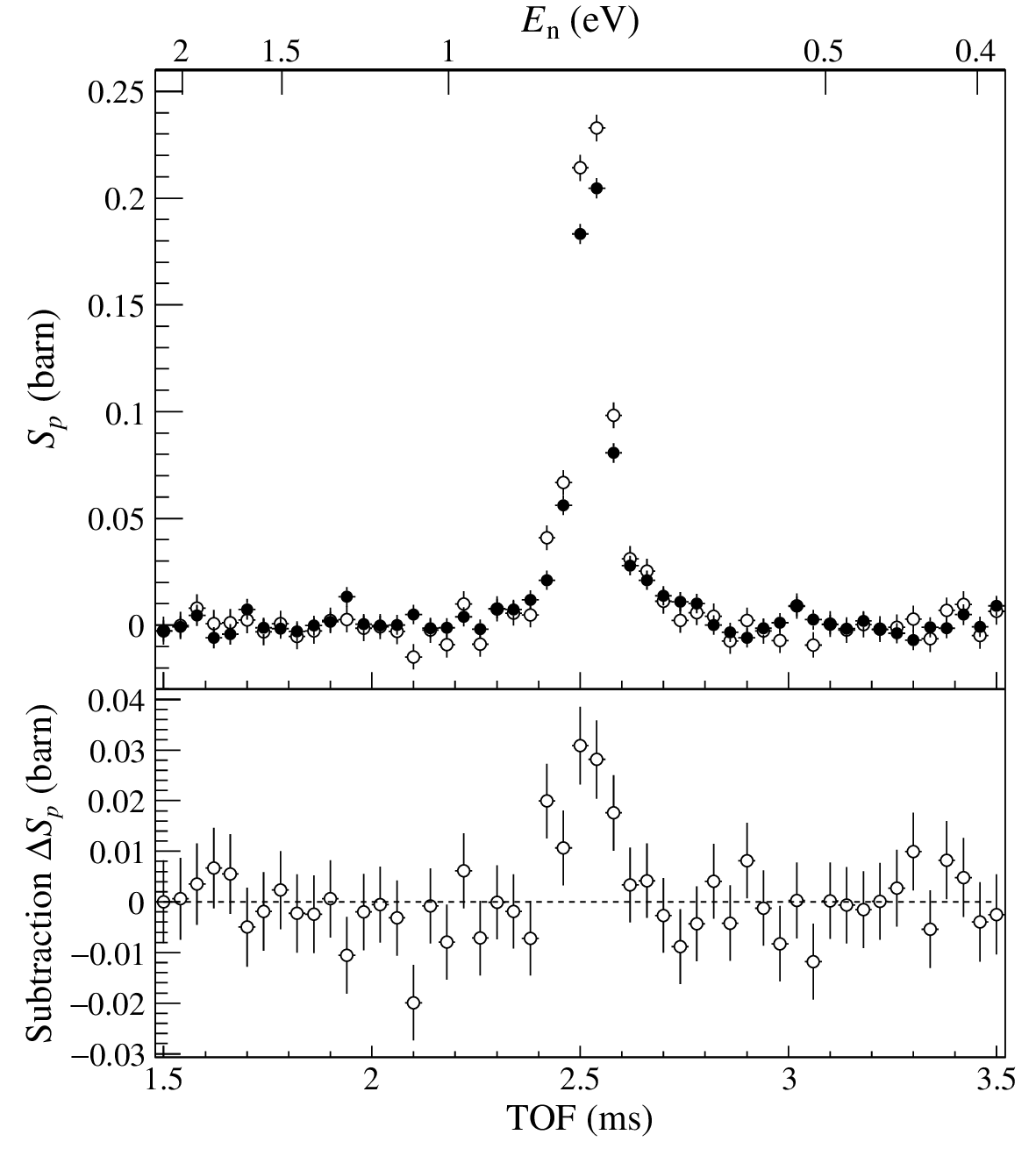}
    \caption{Comparison of the spin-dependent cross section of 0.75-eV p-wave resonance for condition (b) (black circles) and (c) (white circles) with $\vartheta_{k\sigma}=0^\circ$ (top). The differences in spin-dependent cross-sections at different target temperatures are shown in the bottom panel.}
    \label{fig:sub_asym}
\end{figure}

To obtain the spin-dependent cross section $S_p$ for the 0.75-eV $p$ wave resonance, the contribution of negative $s$-wave resonance shown in Table \ref{table:respar} was fitted with a linear function and subtracted from the sum of spin-dependent cross section, $S$. Figure~\ref{fig:sub_asym} shows the TOF dependence of $S_p$ for the high-nuclear-polarization condition [condition (b)] and the low-nuclear-polarization condition [condition (c)] with same angle, $\vartheta_{k\sigma}=0^\circ$. A clear difference between the two measurements is observed around TOF = 2.53 ms, corresponding to the 0.75-eV $p$-wave resonance of $^{139}$La.
Using the resonance parameters listed in Table~\ref{table:respar}, the averaged spin-dependent cross section with nuclear polarization was evaluated over the resonance region defined by $E_{p}-3\Gamma_{p}\leq E_{\rm n} \leq E_{p}+3\Gamma_{p}$. Here, $\Gamma_p$ is the total width, determined as $\Gamma^{\rm n}_p + \Gamma_p^\gamma$. The obtained values are listed in Table~\ref{table:spindeocross}.

\begin{table}[htbp]
\centering
\caption{Spin-dependent cross section, $S_p$ at $p$-wave resonance.}
\label{table:spindeocross}
\begin{ruledtabular}
\begin{tabular}{ccc|c}
Condition & $\vartheta_{k\sigma}$ & $T_{\rm sample}$ & $S_p~(\times 10^{-2})~\rm b$ \\ \hline\hline
(a) & $30^\circ$ & 0.3 K & $5.18\pm 0.24$ \\
(b) & $0^\circ$ & 0.3 K & $6.03\pm 0.15$ \\
(c) & $0^\circ$ & 5 K & $6.83\pm 0.19$ \\
\end{tabular}
\end{ruledtabular}
\end{table}

The $({\bm \sigma}\cdot \hat{\bm k}_n)(\hat{\boldsymbol{k}}_{n}\cdot\hat{\boldsymbol{I}})$ correlation contribution was evaluated using two independent approaches. The first approach utilized measurements at different angles between the neutron spin and momentum, together with the previously measured spin-spin correlation cross section. The second approach exploited the difference in the measured cross sections obtained at different nuclear polarization values, which eliminates the nuclear-polarization-independent contributions. The consistency between these two evaluations provides an independent validation of the extracted correlation cross section.

First, the measured spin-dependent cross section, $S_p$, consists of three contributions, as shown in Eq.~(\ref{eq:spin_dep_cross}). The cross section proportional to the neutron helicity was determined using the previously measured spin-independent cross section calculated using resonance parameters listed in Table~\ref{table:respar}, and the longitudinal asymmetry, $A_L=9.55\pm 0.35\%$~\cite{PhysRevC.44.2187}, as follows:
\begin{equation}
    \sigma_{{\bm \sigma}\cdot \hat{\bm k}_n}=(6.75\pm 0.25)\times 10^{-2}~\rm b . \label{eq:sigma_PV}
\end{equation}
After subtracting the contribution of $\sigma_{{\bm \sigma}\cdot \hat{\bm k}_n}$ by taking its angular dependence into account, the spin-dependent cross sections normalized by the nuclear polarization at $T_{\rm sample}=0.3~\rm K$ are obtained as follows:
\begin{equation}
  \begin{aligned}
    \sigma(\vartheta_{k\sigma}=30^\circ) &=\sigma_{\boldsymbol{\sigma}\cdot \hat{\boldsymbol{I}}}+\frac{3}{4}\sigma_{({\bm \sigma}\cdot \hat{\bm k}_n)(\hat{\boldsymbol{k}}_n \cdot \hat{\boldsymbol{I}})} \\
    &= 1.19 \pm 0.57~{\rm b}, \\  \sigma(\vartheta_{k\sigma}=0^\circ)&=\sigma_{\boldsymbol{\sigma}\cdot \hat{\boldsymbol{I}}}+\sigma_{({\bm \sigma}\cdot \hat{\bm k}_n)(\hat{\boldsymbol{k}}_n \cdot \hat{\boldsymbol{I}})}=1.30 \pm 0.41~{\rm b} \label{eq:BKsig}.  
  \end{aligned}  
\end{equation}
The spin-spin interaction cross section between the neutron and La target, $\sigma_{\boldsymbol{\sigma}\cdot \hat{\boldsymbol{I}}}$, has previously been measured as follows~\cite{PhysRevC.109.044606}:
\begin{equation}
\sigma_{\boldsymbol{\sigma}\cdot \hat{\boldsymbol{I}}}=-0.26\pm 0.08~\rm b . \label{eq:sigma_BL22}
\end{equation}
Using these values, the cross section associated with the correlation between neutron momentum, neutron spin, and nuclear spin, $\sigma_{({\bm \sigma}\cdot \hat{\bm k}_n)(\hat{\boldsymbol{k}}_{n} \cdot \hat{\boldsymbol{I}})}$, was extracted from the measurement performed at the lower target temperature, where $P_I\sim 0.55\%$ [condition (a) and (b)], after correcting for the angular dependence characterized by $\vartheta_{k\sigma}$, and obtained as follows:
\begin{equation}
    \sigma_{({\bm \sigma}\cdot \hat{\bm k}_n)(\hat{\boldsymbol{k}}_n \cdot \hat{\boldsymbol{I}})}=1.68\pm 0.38~\rm b. \label{eq:sigma_Kprime}
\end{equation}

Second, by comparing the spin-dependent cross sections obtained at different nuclear polarizations, we can isolate the component that depends on the nuclear polarization. For the measurements at $\vartheta_{k\sigma}=0^\circ$ listed in Table~\ref{table:spindeocross}, the difference between the results obtained at $T_{\rm sample}= 0.3~\rm K$ and $T_{\rm sample}= 5~\rm K$ is given as follows:
\begin{equation}
    \frac{\Delta S_p}{\Delta P_I}=1.54\pm 0.47~\rm b. \label{eq:sub_sigma}
\end{equation}
This difference originates from the terms dependent on nuclear-polarization, $\sigma_{\boldsymbol{\sigma}\cdot \hat{\boldsymbol{I}}}+\sigma_{({\bm \sigma}\cdot \hat{\bm k}_n)(\hat{\boldsymbol{k}}_{n} \cdot \hat{\boldsymbol{I}})}$, because the helicity-dependent contribution, $\sigma_{{\bm \sigma}\cdot \hat{\bm k}_n}$, is common to both measurements. Taking into account the cross section $\sigma_{\boldsymbol{\sigma}\cdot \hat{\boldsymbol{I}}}$ shown in Eq. (\ref{eq:sigma_BL22}), the cross section $\sigma_{({\bm \sigma}\cdot \hat{\bm k}_n)(\hat{\boldsymbol{k}}_{n} \cdot \hat{\boldsymbol{I}})}$ was obtained as
\begin{equation}
    \sigma_{({\bm \sigma}\cdot \hat{\bm k}_n)(\hat{\boldsymbol{k}}_n \cdot \hat{\boldsymbol{I}})}=1.80\pm 0.47~\rm b. \label{eq:K_res_sub}
\end{equation}
The values obtained using the two approaches, as given in Eqs. (\ref{eq:sigma_Kprime}) and (\ref{eq:K_res_sub}), agree within the statistical uncertainty. This demonstrates that taking the difference between measurements performed with different nuclear polarization values allows the nuclear-polarization-independent cross section to be eliminated. The magnitude of the resulting cross section is also consistent with that of the helicity-dependent cross section measured in past study~\cite{PhysRevC.44.2187}.

\section{Discussion}

\subsection{Angular Dependence} 
As shown in Eq.~(\ref{eq:spin_dep_cross}), the obtained spin-dependent cross section can be decomposed into terms that depend on the nuclear polarization $P_I$ and terms that depend on the angle $\vartheta_{k\sigma}$. Therefore, measurements at multiple angles $\vartheta_{k\sigma}$ can, in principle, separate these contributions from that of $\sigma_{\boldsymbol{\sigma}\cdot \hat{\boldsymbol{I}}}$, which is independent of the angle. We compare the two spin-dependent cross sections obtained at different values of $\vartheta_{k\sigma}$ with the same nuclear polarization, as shown in Table \ref{table:spindeocross}. When the cross section obtained at $\vartheta_{k\sigma}=0^\circ$ is multiplied by $\cos(30^\circ)$ to account for the angular difference between the two measurements, we obtain $S_p=(5.22\pm 0.13)\times 10^{-2}$. 
This value agrees with the cross section obtained at $\vartheta_{k\sigma}=30^\circ$. This agreement indicates that the difference between the cross sections at the two angles is primarily due to the angular dependence of the $\sigma_{{\bm \sigma}\cdot \hat{\bm k}_n}$ contribution, which is much larger than the $\sigma_{({\bm \sigma}\cdot \hat{\bm k}_n)(\hat{\boldsymbol{k}}_n \cdot \hat{\boldsymbol{I}})}$ contribution under the present experimental conditions.
We now consider the angular dependence of $\sigma_{({\bm \sigma}\cdot \hat{\bm k}_n)(\hat{\boldsymbol{k}}_n \cdot \hat{\boldsymbol{I}})}$. The results in Eq.~(\ref{eq:BKsig}) show no significant angular dependence in the combined contribution of the spin-spin correlation and the correlation involving the neutron spin, the nuclear spin, and the neutron momentum  within the present experimental uncertainty. This is attributable to the low nuclear polarization of $P_I\sim 0.55\%$ in the present measurement. A measurement with higher statistics at a higher nuclear polarization may reveal a significant angular dependence. Thus, the angular dependence observed in the present measurement is predominantly attributed to the helicity-dependent cross section, while no significant angular dependence associated with the correlation among the neutron momentum, neutron spin, and nuclear spin, is resolved within the present experimental uncertainty.

\subsection{Comparison with the theoretical calculation} \label{subsec:comparison}

The spin-dependent cross sections obtained from this measurement can be interpreted in terms of the correlation terms of the forward scattering amplitude, as described in Eq.~(\ref{eq:SA_all}). Here, $C'$ corresponds to the helicity-dependent term, $B'$ to the spin-spin interaction term, and $K'$ to the correlation term involving the neutron spin, the nuclear spin, and the neutron momentum. Although these cross sections also contain other correlation terms, they have been neglected due to their small contributions, as discussed in Appendix~\ref{sec:SA}. Consequently, the cross section associated with the correlation between the neutron momentum, the neutron spin, and the nuclear spin obtained by Eq.~\ref{eq:sigma_Kprime} can be interpreted as a cross section that depends on $K'$, as follows:
\begin{equation}
    \frac{4\pi}{k}{\rm Im}K'= 1.68\pm 0.38~\rm b.\label{eq:sigma_Kprime_hikaku}
\end{equation}

\subsection{The partial neutron width of the $p$-wave resonance} \label{subsec:phi_giron}
\begin{figure}
    \centering
    \includegraphics[width=1.0\linewidth]{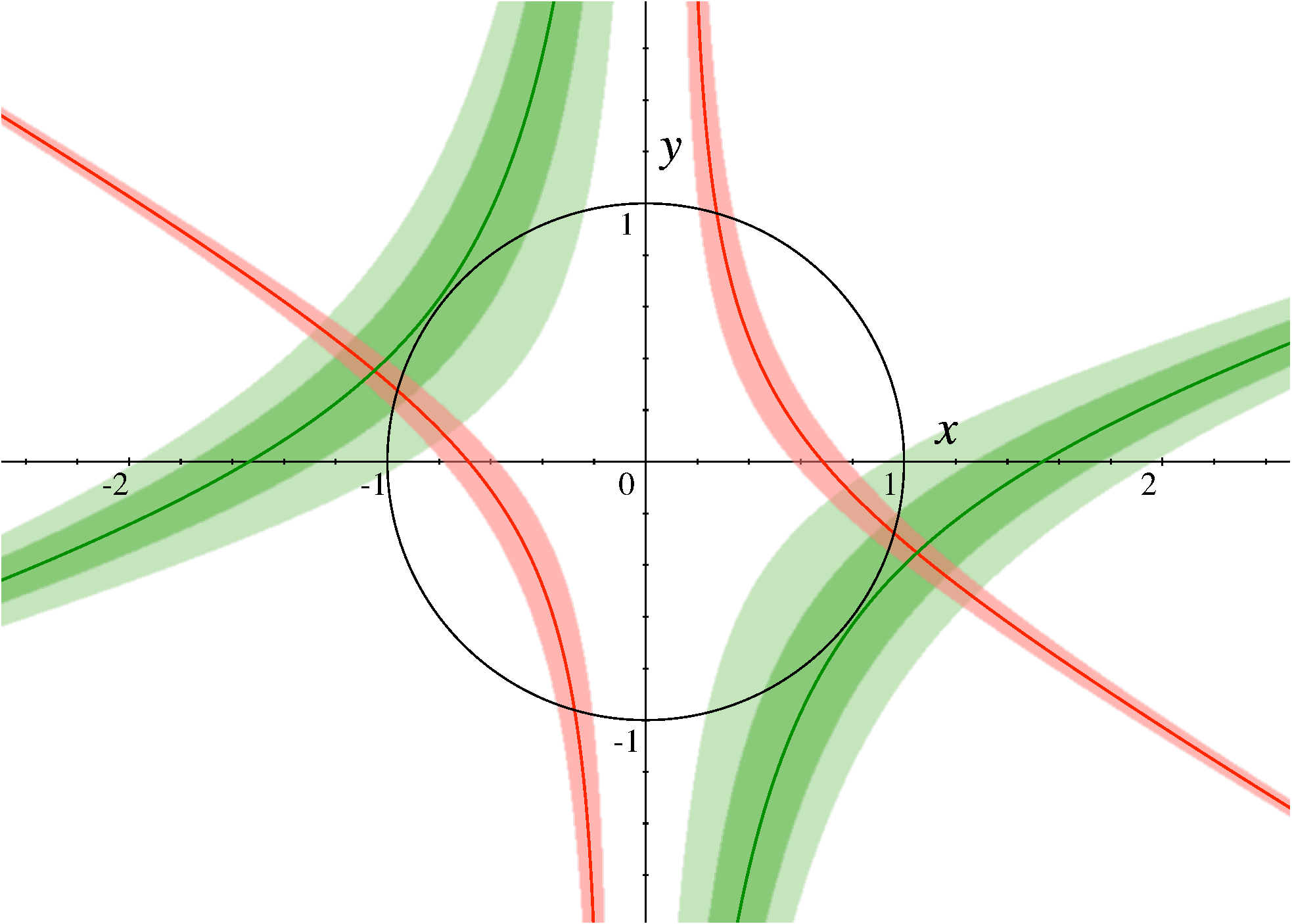}
    \caption{Visualization of the constraints on the mixing angle $\phi$ in the $(x,y)$ plane. The green solid line represents the central value obtained in the present study, while the dark-green shaded region and the light-green shaded region indicate the $1\sigma$ and $2\sigma$ uncertainty ranges, respectively. The red solid line and red shaded region represent the central value and $1\sigma$ uncertainty range obtained in the previous study using Eq.~(18) of Ref.~\cite{PhysRevC.109.044606}.}
    \label{fig:comparison_tanienn}
\end{figure}

In the following, we compare the sum of the spin-dependent cross sections associated with the spin-spin interaction and the projected-spin correlation, corresponding to the $B'+K'$ contribution, with the prediction of the $s$-$p$ mixing model. The sum of the spin-dependent cross section that depends on the nuclear polarization, $P_I$, can be expressed in terms of the resonance parameters and neutron partial widths, following the formalisms presented in Refs.~\cite{PRC102} and \cite{10.1093/ptep/ptag088}. The spin-dependent cross section at the $p$-wave resonance can be calculated using the explicit theoretical expression of $B'$ and $K'$ as~\cite{10.1093/ptep/ptag088}
\begin{equation}
\begin{aligned}
&\frac{4\pi}{k}\left({\rm Im}B'+{\rm Im}K'\right) \\
&=\frac{\pi}{16k^2}\frac{\Gamma^n_p\Gamma_p}{(E-E_p)^2+(\Gamma_p/2)^2}
\left(7x^2-4\sqrt{35}xy+\frac{1}{5}y^2\right),\\
&\hspace{7cm} {\rm for}\ \vartheta_{k\sigma}=0^\circ.
\end{aligned}
\label{eq:ImBK}
\end{equation}
where $x$ and $y$ are the fractions of the total neutron partial width for $p$-wave resonance, and defined by~\cite{FLAMBAUM1985352}
\begin{equation}
    x^2\equiv \frac{\Gamma^n_{p,j=1/2}}{\Gamma^n_p},\quad y^2\equiv \frac{\Gamma^n_{p,j=3/2}}{\Gamma^n_p}.
\end{equation}
Since $x^2+y^2=1$, we introduce the mixing angle $\phi$ as $x=\cos\phi$ and $y=\sin\phi$, following Ref.~\cite{PRC102}. We first use the experimental result at $\vartheta_{k\sigma}=0^\circ$ to constrain the mixing angle $\phi$. By evaluating the Breit-Wigner function in Eq.~(\ref{eq:ImBK}) over the energy range $E_p-3\Gamma_p\leq E_{\rm n}\leq E_p+3\Gamma_p$, we obtain 
\begin{equation}
\begin{aligned}
    1.30 \pm 0.41 =0.079\left(7x^2-4\sqrt{35}xy+\frac{1}{5}y^2\right)\\ {\rm for~}\vartheta_{k\sigma}=0^\circ . \label{eq:comparison_BK_exp_theo}
\end{aligned}
\end{equation}
Here, the Breit-Wigner function was evaluated by taking into account the broadening of the resonance shape due to the neutron emission-time distribution at ANNRI and the Doppler effect~\cite{KINO201158}. The resulting constraint on $\phi$ is illustrated in Fig.~\ref{fig:comparison_tanienn}, together with the constraint obtained in the previous neutron transmission measurement, represented by Eq.~(18) of Ref.~\cite{PhysRevC.109.044606}. Although the central value of the present result does not yield a solution within the physically allowed region ($x^2+y^2=1$), the result is consistent with the previous measurement within the statistical uncertainties.




An independent determination of the mixing angle was obtained from previous neutron transmission measurement~\cite{PhysRevC.109.044606} and $(n,\gamma)$ reaction measurements ~\cite{PhysRevC.97.034622,PhysRevC.104.014601,PhysRevC.101.064624,PhysRevC.111.034611}, which produced $\phi=(164\pm4)^\circ$~\cite{PhysRevC.109.L041602}. The spin-dependent cross sections calculated for the two measurement angles $\vartheta_{k\sigma}$ using this mixing angle $\phi$ are as follows:
\begin{equation}
\begin{aligned}
    \frac{4\pi}{k}\left({\rm Im}B'+\frac{3}{4}{\rm Im}K'\right)&=0.70\pm 0.09~{\rm b}~ (\vartheta_{k\sigma}=30^\circ),\\
    \frac{4\pi}{k}\left({\rm Im}B'+{\rm Im}K'\right)&=1.02\pm 0.09~{\rm b}~ (\vartheta_{k\sigma}=0^\circ). \label{eq:BKsig_theo} 
\end{aligned}
\end{equation}
The experimental results represented by Eq.~(\ref{eq:BKsig}) were consistent with the calculated values as shown in Eq.~(\ref{eq:BKsig_theo}). We therefore conclude that the sum of the $\bm{\sigma}\cdot \hat{\bm I}$ correlation and the $({\bm \sigma}\cdot \hat{\bm k}_n)(\hat{\boldsymbol{k}}_{n}\cdot\hat{\boldsymbol{I}})$ correlation cross sections was consistent with the prediction of the $s$-$p$ mixing model.


\section{CONCLUSION}
We successfully extracted for the first time the spin-dependent cross section associated with the $(\boldsymbol{\sigma}\cdot\hat{\boldsymbol{k}}_{n})(\hat{\boldsymbol{k}}_{n}\cdot\hat{\boldsymbol{I}})$ correlation, obtaining $\sigma_{(\boldsymbol{\sigma}\cdot\hat{\boldsymbol{k}}_{n})(\hat{\boldsymbol{k}}_{n}\cdot\hat{\boldsymbol{I}})}=1.68\pm0.38~\rm b$. Furthermore, the sum of the cross sections associated with the $\boldsymbol{\sigma}\cdot\hat{\boldsymbol{I}}$ and $(\boldsymbol{\sigma}\cdot\hat{\boldsymbol{k}}_{n})(\hat{\boldsymbol{k}}_{n}\cdot\hat{\boldsymbol{I}})$ correlations was found to be consistent with the prediction of the $s$-$p$ mixing model using the mixing angle $\phi$ of this $p$-wave resonance obtained in a previous study. These results provide an important experimental basis for evaluating the sensitivity and systematic uncertainties of future TRIV searches. A comprehensive analysis combining all parity-even and parity-odd spin-dependent measurements would be valuable for obtaining a consistent determination of the parameters in the $s$-$p$ mixing model for the 0.75-eV $p$-wave resonance in the $^{139}$La + n system.

\begin{acknowledgments}
This study was financially supported by the Grants-in-Aid for Scientific Research (24H00222, 25K01024, 24K08311) and the Grant-in-Aid for JSPS Fellows (25KJ1436, 26KJ1327). This work was also made possible through financial support from JST SPRING, Grant Number JPMJSP2125. The authors would like to thank the staff of beamline 04 for the maintenance of the beamline, the staff of beamline 15, the neutron science section and the instrumentation technology development section for the preparation and the operation of the superconducting magnet and the refrigerator. The authors also thank MLF and J-PARC for operating the accelerators and the neutron production target. The authors also thank the Technical Center, School of Science, Nagoya University, for technical support in the development and construction of the spin-filter system and the sample holder for the polarized nuclear target. The neutron experiment at the MLF of the J-PARC was performed under user programs Nos. 2025A0264, 2025A0357 and 2026A0257. L.~Hebenstiel and W.~M.~Snow acknowledge support from US National Science Foundation grants PHY-2209481 and PHY-2609888 and from the Indiana University Center for Spacetime Symmetries.
\end{acknowledgments}

\appendix

\section{Estimation of Background Contributions} \label{sec:BGestimate}
The background contributions in this experiment were classified into two categories: neutrons scattered by the target and neutrons that reached the detector without passing through the target. These two contributions were evaluated separately.

The number of neutrons scattered by the target was evaluated using measurements with a $^3$He detector and numerical simulations. Based on these results, the fraction of scattered neutrons expected to be detected at the position of the Li-glass detector used for transmission measurements was estimated. The estimated ratio of scattered neutrons from the target to transmitted neutrons was approximately $4.1\times10^{-7}$. This value is sufficiently small compared with the statistical uncertainty in the transmitted-neutron counts. Therefore, the background contribution from neutrons scattered by the target was considered negligible.

Next, we consider background events caused by neutrons that reach the detector without passing through the target. Such neutrons can be scattered by structures surrounding the detector or produce signals in neighboring pixels that leak into the pixel being analyzed through optical crosstalk. As a result, these events can contaminate the signal attributed to neutrons transmitted through the target. Installing a collimator reduces the number of such neutrons reaching the detector, thereby suppressing this background contribution. To investigate this effect, the target transmission was measured with different collimator apertures.

To quantify this background contribution, we introduce the background event counts as follows. The numbers of detected events measured without and with the target are expressed as
\begin{equation}
    N_{\rm Blank}=N_0+N_{\rm BG}^{\rm Blank}.
\end{equation}
and
\begin{equation}
    N_{\rm La}=N_0T+N_{\rm BG}^{\rm La},
\end{equation}
respectively. Here, $N_0$ is the number of neutrons passing through the ideal beam path, $T$ is the target transmission, and $N_{\rm BG}^{\rm Blank}$ and $N_{\rm BG}^{\rm La}$ are the background event counts measured without and with the target, respectively. Defining the background fractions as
\begin{equation}
\begin{aligned}
    R_{\rm BG}^{\rm Blank}&\equiv \frac{N_{\rm BG}^{\rm Blank}}{N_0}, \\
    R_{\rm BG}^{\rm La}&\equiv \frac{N_{\rm BG}^{\rm La}}{N_0T},
\end{aligned}
\end{equation}
the ratio of the measured transmission $T'$ to the calculated transmission $T$ is given by
\begin{equation}
    \frac{T'}{T}
    =\frac{1+R_{\rm BG}^{\rm La}}{1+R_{\rm BG}^{\rm Blank}} .
    \label{eq:trans_ratio}
\end{equation}
To estimate the background fractions, a measurement was performed using a neutron beam collimated to a size comparable to that of a single pixel of the pixelated Li-glass detector. The beam was directed onto a specific pixel, and the number of events detected in the other, non-irradiated pixels was used to evaluate the event leakage between pixels. The distance dependence of this leakage was fitted with a Lorentzian function. The resulting function was then used to estimate the background event counts under each measurement condition.

The relationship between the estimated background fraction and the ratio $T'/T$ was investigated. The results showed that the deviation of $T'/T$ from unity increased with increasing background fraction. This relationship was approximated by a linear function, which was used to estimate the background fraction $R_{\rm BG}^{\rm La}$ from the value of $T'/T$ obtained in the asymmetry measurements.

The background correction was applied individually to each detector pixel using the corresponding estimated background ratio. The resulting values of $R_{\rm BG}^{\rm La}$ were averaged over the detector pixels to obtain representative values of 0.16 for the January 2026 measurements, in which no collimator was used, and 0.06 for the June 2026 measurements, in which a $10~\rm{mm}\times24~\rm{mm}$ collimator was used. The uncertainties in the correction factors, $(1+R_{\rm BG}^{\rm La})$, arising from counting statistics and the fitting function were estimated to be less than 1\%. These background ratios were used to correct the measured asymmetries for the contribution from neutrons that did not pass through the La target as described in Sec.~\ref{subsec:BG_cor}.


\section{Areal density of the La target} \label{sec:rhod}
The areal density of the La target, $\rho d$, was determined using the same experimental setup as that used in the previous La cross-section measurement at ANNRI~\cite{Endo_La}. Two types of lithium-glass scintillation detectors were employed: a $^6$Li-enriched scintillator (GS20, 90\% enrichment) and a $^7$Li-enriched scintillator (GS30, 99.99\% enrichment). Both scintillators had dimensions of $50 \times 50 \times 1$ mm$^3$ and nearly identical $\gamma$-ray sensitivities. The $^6$Li scintillator has a high sensitivity to neutrons due to the large neutron-capture cross section of $^6$Li (940 barn at 25 meV), whereas the neutron sensitivity of $^7$Li is negligibly small.

Three transmission measurements were performed: the natural metallic La target (same sample for transmission measurement of the spin-dependent cross section) measurement, the empty-target measurement, and the measurement using the neutron resonance filters described in Sec.~\ref{subsec:neutron_det}. The La transmission was obtained by correcting the $\gamma$-ray background using the data from the $^7$Li-enriched scintillator. The obtained transmission spectrum was fitted using the resonance parameters listed in Table~\ref{table:respar} reported in Ref.~\cite{Endo_La}, yielding an areal density of $\rho d = 0.0478 \pm 0.0001~\rm{atoms/barn}$. This value was used for the extraction of the spin-dependent cross section described in Sec.~\ref{subsec:spin_dep_cs}.

\section{Spin observables in transmission through polarized $^{139}$La} \label{sec:SA}

Based on Ref.~\cite{Kabir,Stodolsky}, we provide an optical description of neutron spin dynamics within a polarized target medium. The asymmetry measured in this experimental setup corresponds to the analyzing power of polarized La and can be expressed as follows:
\begin{equation}
\varepsilon_S(\vartheta_{kI})=X_I(\vartheta_{kI})+Y_I(\vartheta_{kI}) . \label{eq:Analyzing_power_Phase-1}
\end{equation}
Here, the asymmetries $X_I(\vartheta_{kI})$ and $Y_I(\vartheta_{kI})$ are defined as
\begin{equation}
\begin{aligned}
    X_I(\vartheta_{kI})&\equiv -2p_n\frac{\operatorname{Re}\left(A^* D\right)\sin\vartheta_{kI} + \operatorname{Re}\left(A^* C\right)\cos\vartheta_{kI}}{|A|^2+|B|^2+|C|^2+|D|^2}, \\
    Y_I(\vartheta_{kI}) &\equiv -2p_n\frac{\operatorname{Im}\left(B^* C\right)\sin\vartheta_{kI}+\operatorname{Im}\left(D^* B\right)\cos\vartheta_{kI}}{|A|^2+|B|^2+|C|^2+|D|^2}.
\end{aligned}  \label{eq:Phase-1_XY}
\end{equation}
The coefficients $A, B, C,$ and $D$ are related to the forward scattering amplitude, as described in Eq.~(A7) of Ref.~\cite{10.1093/ptep/ptag088}. In this context, the asymmetry $Y_I(\vartheta_{kI})$ is sensitive to $D'$, which represents a TRIV correlation term in the forward scattering amplitude. Since $Y_I(\vartheta_{kI})$ is proportional to $\sin^2\vartheta_{kI}\cos\vartheta_{kI}$, it becomes 0 when $\vartheta_{kI}=180^\circ$ ($\vartheta_{k\sigma}=0^\circ$). Furthermore, using the upper limit of the TRIV matrix element, $W_T$, obtained from Ref.~\cite{10.1093/ptep/ptag088}, the magnitude of $Y_I(\vartheta_{kI})$ is calculated to be less than $10^{-12}$. This is due to the fact that $Y_I(\vartheta_{kI})$ is proportional to the square of the nuclear polarization, and the effect of the pseudomagnetic field caused by the high magnetic field applied to the target cannot be ignored. Consequently, the asymmetry obtained in this measurement can be approximated as $\varepsilon_S(\vartheta_{kI}) \simeq X_I(\vartheta_{kI})$. The asymmetry $X_I(\vartheta_{kI})$ can be expressed as follows:
\begin{equation}
   X_I(\vartheta_{kI})\simeq  -p_n\tanh\left(\frac{4\pi\rho d}{k}{\rm Im}(\beta_{\hat{\bm I}}+\beta_{\hat{\bm k}_n}\cos\vartheta_{kI})\right). \label{eq:asym_X_kai}
\end{equation}
Here, $\beta_{\hat{\bm I}}$ and $\beta_{\hat{\bm k}_n}$ correspond to the spin-spin correlation term and the correlation term between the neutron spin and the neutron momentum within the forward scattering amplitude, respectively, as described in Eq.~(\ref{eq:SA_all}).
The coefficients $B',C',F',K'$ and $B'_3$ are the coefficients of the correlation terms in the forward scattering amplitude for polarized $^{139}$La target and polarized neutrons, as defined in Refs.~\cite{PRC102,10.1093/ptep/ptag088}. Here, the dominant correlation term in $\beta_{\hat{\bm I}}$ is $B'$, while the contributions from $F'$ and $B'_3$ are at most $2 \times 10^{-3}$ relative to $B'$. Under our experimental conditions, the nuclear polarization values $P_1$, $P_2$, and $P_3$ were $P_I = P_1 = 5.5 \times 10^{-3}$, $P_2 = 2.1 \times 10^{-5}$, and $P_3 = 6.0 \times 10^{-8}$, respectively. Furthermore, the dominant correlation terms in $\beta_{\hat{\bm k}_n}$ are $C'$ and $K'$. The magnitude of $K'$ is approximately 10\% of $C'$, and the contributions from $F'$ and $B'_3$ are at most $3 \times 10^{-6}$ relative to $C'$. Additionally, the magnitude of $B'$ is approximately 3\% of $C'$. Consequently, the spin-correlation terms in the asymmetry expressed in Eq.~(\ref{eq:asym_X_kai}) can be written as follows, using only the dominant correlation terms

\begin{equation}
   \beta_{\hat{\bm I}}+\beta_{\hat{\bm k}_n}\cos\vartheta_{kI}\simeq P_1B'+C'\cos\vartheta_{kI}+P_1K'\cos^2\vartheta_{kI}. \label{eq:asym_X_kai}
\end{equation}
Therefore, as discussed in Sec.~\ref{subsec:comparison}, the spin-dependent cross sections obtained from this measurement can be compared with theoretical calculations by considering the contributions of $C'$, $B'$, and $K'$.

\bibliography{apssamp}

\end{document}